\ifdefined\pdfminorversion\pdfminorversion=7\relax\fi
\documentclass[aps,preprint,onecolumn,12pt,titlepage,superscriptaddress,longbibliography]{revtex4-2}
\usepackage[T1]{fontenc}
\usepackage[utf8]{inputenc}
\usepackage{amsmath,amssymb,graphicx,etoolbox,upgreek}
\usepackage[colorlinks=true,citecolor=blue,linkcolor=blue,urlcolor=blue]{hyperref}
\hypersetup{pdftitle={Topology-Enforced Charge Fluctuations at Atom-Free Inversion Centers},pdfauthor={Sungkyun Ahn, Sunam Jeon, Youngkuk Kim}}
\makeatletter
\def\@hangfroms@section#1#2{#1#2}
\AtBeginDocument{%
  \renewcommand{\section}{\@startsection{section}{1}{\z@}
    {-14pt}{6pt}{\normalfont\normalsize\bfseries}}%
  \renewcommand{\subsection}{\@startsection{subsection}{2}{\z@}
    {-9pt}{3pt}{\normalfont\small\bfseries}}%
}
\g@addto@macro\frontmatter@title@format{\leftskip=1.3in plus 1fil\rightskip=\leftskip}
\renewcommand{\frontmatter@abstractwidth}{\textwidth}
\g@addto@macro\frontmatter@abstractfont{\normalsize\bfseries\boldmath}
\patchcmd{\frontmatter@abstract@produce}{\preprintsty@sw}{\@secondoftwo}{}{
  \PackageError{manuscript}{Cannot adjust the preprint abstract page break}{}
}
\makeatother
\AtBeginDocument{\linespread{1.7142857}\selectfont}
\begin{document}
\raggedbottom
\title{Topology-Enforced Charge Fluctuations at Atom-Free Inversion Centers}
\author{Sungkyun Ahn}
\affiliation{Department of Physics, Sungkyunkwan University, 2066 Seobu-ro, Jangan-gu, Suwon, Gyeonggi-do 16419, Republic of Korea}
\author{Sunam Jeon}
\affiliation{Department of Physics, Sungkyunkwan University, 2066 Seobu-ro, Jangan-gu, Suwon, Gyeonggi-do 16419, Republic of Korea}
\author{Youngkuk Kim}
\email{youngkuk@skku.edu}
\affiliation{Department of Physics, Sungkyunkwan University, 2066 Seobu-ro, Jangan-gu, Suwon, Gyeonggi-do 16419, Republic of Korea}
\begin{abstract}
Topological bounds constrain the integrated quantum metric of an insulator, yet its spatial distribution within the unit cell remains undetermined. We show that in a noninteracting lattice band insulator, an odd number of occupied Wannier orbitals at an atom-free inversion center enforces a nonzero corner charge fluctuation in a window around the center. The signed sum of amplitudes between inversion partners fixes the inversion index, and their squared magnitudes bound the window fluctuation. In a first-principles-derived model of $\gamma$-graphyne, the bound guarantees about 7\% of the ring-center fluctuation and 9\% at each bond center in the undeformed Stiefel--Whitney insulator. At the trivial endpoint the bound vanishes and the fluctuation stays finite. Site-resolved occupation snapshots measure the fluctuation directly. In real Slater states, two- and four-site correlations can recover inversion parity from a connected set of pair amplitudes. The position of Wannier charge thus determines a local signature of bulk quantum geometry.
\end{abstract}
\maketitle

\section*{Introduction}

Band topology places lower bounds on the quantum geometry of Bloch states, the property that governs the superfluid weight of flat bands, the stability of fractional Chern insulators and the localization of electrons in insulators~\cite{Peotta2015Flat,Roy2014Geometry,Parameswaran2012Density,Marzari1997Wannier,Souza2000Localization,Resta2011Geometry}. These bounds share one origin. Topology imposes a minimum spread on the occupied orbitals, and the quantum metric measures that spread. In a Chern band the trace of the metric is at least the magnitude of the Berry curvature at every momentum, so the absolute Chern number bounds a Brillouin-zone integral of the metric~\cite{Roy2014Geometry,Onishi2024Structure}. The Euler class carries this argument to pairs of real bands and bounds the geometric superfluid weight in models of twisted bilayer graphene~\cite{Xie2020Superfluid,Yu2025Wilson}, and real-space invariants carry it to obstructed atomic insulators with Wannier centers away from the atoms~\cite{HerzogArbeitman2022Bounds}. These topological lower bounds on the integrated metric leave the spatial distribution of the metric within the unit cell undetermined.

The same geometry is a property of the ground state, measurable as charge fluctuation. The second cumulant of the electronic position gives the integrated metric of a band insulator~\cite{Souza2000Localization,Resta2011Geometry}, and the long-wavelength static structure factor gives the quantum weight~\cite{Onishi2024Structure,Onishi2025QuantumWeight}, recently measured by inelastic x-ray scattering on lithium fluoride~\cite{IXS2025LiF}. Number fluctuations of a subregion extend this access to real space~\cite{Klich2009Noise,Song2012Bipartite}, and their corner contribution recovers the integrated metric in the small-angle limit~\cite{Tam2024Corner,Wu2025Corner}. A quantum gas microscope records every site occupation in a single image, so any partition can be evaluated on the same data~\cite{Bakr2009Microscope,Sherson2010Microscope}. The static structure factor and the integrated metric sum correlations at fixed displacement over the whole crystal. Site-resolved images retain the absolute positions of the correlated sites.

In an obstructed atomic insulator the topology itself is a statement about a position inside the unit cell. Band representations place Wannier charge at an empty bond or plaquette center instead of an atom~\cite{Bradlyn2017TQC,Cano2018EBR,Xu2024FillingEnforced}, and a symmetric termination exposes this displaced charge as a filling anomaly and a fractional corner charge~\cite{Benalcazar2019Corner,Schindler2019Corners,WatanabePo2021}. Consider a two-dimensional spinless band insulator with commuting inversion and time reversal, an even number of occupied bands, zero polarization and an inversion-adapted basis of exponentially localized occupied Wannier orbitals. A nontrivial second Stiefel--Whitney number then requires an odd Wannier count at each of the four inversion centers~\cite{Ahn2018Linking,Ahn2019Euler,Hwang2019Inversion}. Material examples include $\gamma$-graphyne and graphdiyne~\cite{Chen2021Graphyne,Sheng2019Graphdiyne,Lee2020Graphdiyne}. Local Chern, fidelity and rotation markers resolve topology and the metric on lattice sites~\cite{BiancoResta2011,DeSousa2023Fidelity,Velury2025Markers,Jankowski2025SpinBounds}, but these markers provide no lower bound on the charge fluctuation in a window around an atom-free center. The bulk counterpart of the filling anomaly, a topological lower bound on the charge fluctuation at an atom-free Wannier center, has therefore remained unknown.

We show that in the ground state of a two-dimensional noninteracting lattice band insulator, an odd number of occupied Wannier orbitals at an atom-free inversion center enforces a nonzero corner charge fluctuation in a window around that center. The inversion index and the window fluctuation are built from the same occupied-state amplitudes between sites related by inversion through the center. The signed sum of these amplitudes gives the index, and their squared magnitudes enter the fluctuation with positive weight, so an odd index forbids a vanishing fluctuation. For the reference crystal of $\gamma$-graphyne in its Stiefel--Whitney phase, the bound guarantees about 7\% of the ring fluctuation and 9\% at each bond center. At the trivial endpoint the bound vanishes and the window fluctuation stays finite. The same amplitudes appear in site-resolved occupation snapshots, with their magnitudes in two-site covariances and their relative signs in four-site correlations, and the covariance of one carbon bond distinguishes the two endpoints of our hopping path with fewer than two thousand images. A model-calibrated bound on omitted amplitudes connects that bond signal to the full index at these endpoints. The bound locates a topologically required fluctuation around a specified position inside the unit cell.

\section*{Results}
\subsection*{Charge fluctuations at empty inversion centers}
\begin{figure}[p]
\centering\includegraphics[width=4.15in]{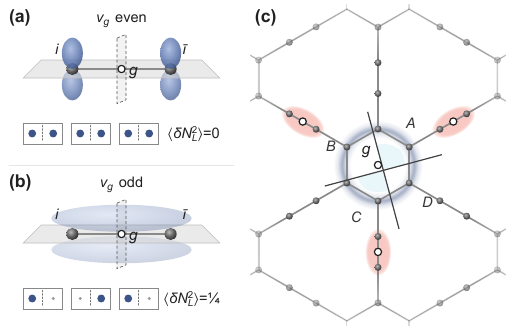}
\caption{Wannier orbitals at an empty inversion center. (a) Two occupied orbitals of opposite parity at $g$ give $\nu_g=0$. They recombine into $p_z$ orbitals on the two partner sites $i$ and $\bar\imath$. Each site then holds one electron, so the number $N_L$ on one side of a bisecting plane is fixed. (b) One occupied orbital leaves an odd index at $g$. In the symmetric isolated dimer shown, its electron occupies either site with equal probability and $N_L$ has variance $1/4$. (c) $\gamma$-graphyne in the Stiefel--Whitney phase. The ring center holds
three $\pi$ orbitals, two even and one odd (navy, $\nu_g=+1$), and each
triple-bond center holds one odd $\pi$ orbital (red, $\nu_g=-1$). Two cuts through a vertex near $g$ define the corner partition with quadrants $A$ to $D$. Orbital shapes are schematic.}
\label{fig:window}
\end{figure}

Consider the Wannier orbitals centered at an empty inversion center $g$. An even and an odd orbital at $g$ combine into two orbitals that are inversion images of each other, and these can move onto a pair of partner sites $i$ and $\bar\imath$ without breaking the symmetry [Fig.~\ref{fig:window}(a)]. In this atomic limit each electron belongs to one atom, and every measurement finds the same number on either side of a plane through $g$. The inversion index $\nu_g$, the number of even orbitals at $g$ minus the number of odd ones, counts the orbitals left unpaired, with their inversion signs.

An odd $\nu_g$ pins at least one orbital at $g$ [Fig.~\ref{fig:window}(b)]. The atomic orbitals contributing to the pinned orbital lie on inversion-related sites. In the isolated dimer of Fig.~\ref{fig:window}(b), a measurement finds the electron on $i$ or on $\bar\imath$ with equal probability, giving variance $1/4$ for the number on one side of the plane. An atom at $g$ could instead host an orbital carrying the index without charge sharing.
The Su--Schrieffer--Heeger chain shows the same contrast in one dimension~\cite{Su1979Solitons}. A cut through the center of a strong bond, the Wannier center of the
dimerized chain, fluctuates with variance at least $1/4$ for every ratio of
the two hoppings, whereas the variance at the center of a weak bond vanishes
in the dimer limit (Supplementary Figure~1 and Supplementary Note~1). In the Stiefel--Whitney phase of $\gamma$-graphyne, the odd count pins at least one orbital at each of the four inversion centers~\cite{Ahn2018Linking,Ahn2019Euler,Hwang2019Inversion} [Fig.~\ref{fig:window}(c) and Supplementary Note~2]. We now make this picture quantitative.

A single straight cut through $g$ registers the shared electron of Fig.~\ref{fig:window}(b), but it also registers every other bond along its length. To assign a fluctuation to a point we use two perpendicular cuts and count electrons in the four quadrants [Fig.~\ref{fig:window}(c)]. A correlated pair separated by only one cut adds to the fluctuation of a straight boundary. A pair separated by both cuts adds to the corner signal
$C(\mathbf v)=-\mathrm{Cov}(N_A,N_C)-\mathrm{Cov}(N_B,N_D)$ of Refs.~\cite{Tam2024Corner,Wu2025Corner},
with $N_X$ the electron number in quadrant $X$ and $\mathbf v$ the vertex. Moving the vertex thus scans the crystal for shared charge, much as a scanning probe scans a surface, while the ground state stays the same.

For one pair of sites the corner signal has a simple geometry. The pair lands in opposite quadrants only for vertices inside a rectangle with the two sites at opposite corners. There the signal equals $|P_{ij}|^2=-\mathrm{Cov}(n_i,n_j)$, with
$P_{ij}=\langle i|P|j\rangle$ the matrix element of the occupied projector
$P$ and $n_i$ the occupation of site $i$. For the shared electron of
Fig.~\ref{fig:window}(b) the signal is $1/4$. An average over the orientation of the cuts turns the rectangle area into the squared pair length divided by $\uppi$, exactly the weight of the pair in the real-space trace of the quantum metric~\cite{Marzari1997Wannier,Souza2000Localization,Resta2011Geometry}. The midpoint fixes the center of each rectangle. A window collects the part of every rectangle that overlaps it, including rectangles centered outside the window. Integration over the whole cell removes this positional information.

We collect the signal around each inversion center. The window $V_g$ of $g$ contains all vertices closer to $g$ than to any other
inversion center. The window fluctuation $F_g$ is the corner signal averaged
over the orientation $\phi$ of the cuts and integrated over this window per
cell area $A_{\rm cell}$. The four windows tile the cell, so they divide the
bulk metric into position-resolved shares,
\begin{equation}
F_g=\frac{1}{A_{\rm cell}}\int_{V_g}\! d^2v\,\langle C(\mathbf v)\rangle_\phi ,
\qquad
\sum_g F_g=\frac{\mathrm{Tr}\,G}{\uppi A_{\rm cell}} ,
\label{eq:window}
\end{equation}
with $\mathrm{Tr}\,G=\frac12\sum_{i\in{\rm cell}}\sum_j|P_{ij}|^2|\mathbf r_i-\mathbf r_j|^2$
the integrated quantum metric per cell (Supplementary Note~3) and $\mathbf r_i$ the position of
site $i$~\cite{Marzari1997Wannier,Souza2000Localization,Resta2011Geometry}.
Two molecular insulators with equal topology, equal integrated metric and equal structure factor at every wave vector already differ in their window fluctuations. The partition thus carries information absent from the integrated metric and the scalar structure factor. We next derive a lower bound on the share at an empty center.

\subsection*{An inversion index bounds the window fluctuation}
The pinned orbital of Fig.~\ref{fig:window}(b) has a compact algebraic form. We write $a_g(i)=\eta_i P_{\bar\imath i}$ for the amplitude of the occupied
projector between a site $i$ and its inversion partner $\bar\imath$ through $g$,
with $\eta_i=\pm1$ the inversion sign of the orbital on $i$ ($\eta_i=-1$ for $p_z$). The sum of these amplitudes over all sites is the trace of inversion in the occupied space, and in an inversion-adapted Wannier basis the same trace counts orbitals at $g$~\cite{Cano2018EBR,Hwang2019Inversion,Velury2025Markers,Hughes2011Inversion,Song2020RSI} (Supplementary Note~2),
\begin{equation}
 \nu_g=\sum_i a_g(i)=\#\,\text{even}-\#\,\text{odd}.
 \label{eq:trace}
\end{equation}
Without an atom at $g$ no site is its own partner, so every term connects two different sites, and an odd $\nu_g$ requires nonzero amplitudes across the center. An atom at $g$ would allow a single on-site amplitude to carry the whole index, with no pair and no fluctuation.

The same pairs reappear in the window fluctuation, but with their signs removed. Each inversion pair $i$, $\bar\imath$ has its rectangle centered at $g$. The overlap with the window has positive area after averaging over cut orientations. Each pair therefore enters $F_g$ with $|a_g(i)|^2$ times a positive geometric weight, set by the pair length and the size of the window (Supplementary Note~4). The index sees the signs of the amplitudes, whereas the fluctuation sees only their magnitudes. This contrast is the heart of the bound. Amplitudes that cancel in $\nu_g$ still add in $F_g$, and an odd $\nu_g$ forbids all of them from vanishing together.

A weighted Cauchy--Schwarz inequality turns this statement into a number (Supplementary Note~4).
We label each unordered pair $\{i,\bar\imath\}$ by $k$, with amplitude
$a_k=a_g(i)$, half-length $r_k$ and weight
$w_k=4\min(r_k^2,h_g^2)/(\uppi A_{\rm cell})$, and $h_g$ the radius of the largest
disk about $g$ inside $V_g$. For an odd index,
\begin{equation}
\begin{aligned}
 F_g&\ \ge\ \sum_k w_k a_k^2\ \ge\ B_g\\
 &=\max_J\frac{\big[\,|\nu_g|/2-|\sum_{k\notin J}a_k|\,\big]_+^2}
 {\sum_{k\in J}w_k^{-1}}\ >\ 0 ,
\end{aligned}
\label{eq:bound}
\end{equation}
with $J$ a finite set of pairs and $[x]_+=\max(x,0)$. For any nonzero $\nu_g$ the same argument applies. Because
$\nu_g=2\sum_k a_k$, the pairs in $J$ carry a net amplitude of at least the
bracket, and localized orbitals let a finite $J$ make the bracket positive~\cite{IsmailBeigi1999Locality,Benzi2013Decay}. The size of $B_g$ depends on the pair lengths and the extent of the orbitals, but its existence depends on topology alone. At the ring center of $\gamma$-graphyne the signed sum approaches the index in steps of either sign, while the weighted squares only grow (Supplementary Figure~2).

\subsection*{Four constrained windows in graphyne}
$\gamma$-Graphyne realizes the picture at four positions in every cell [Fig.~\ref{fig:window}(c)]. Carbon hexagons joined by acetylenic linkers leave the ring center and the midpoints of three triple bonds empty~\cite{Chen2021Graphyne,Liu2019Graphyne}. In the nonpolar phase the polarization ties the parities of the four Wannier counts together, and a nontrivial second Stiefel--Whitney number makes all four odd~\cite{Ahn2018Linking,Ahn2019Euler,Hwang2019Inversion} (Supplementary Note~2). We use a tight-binding model of the out-of-plane carbon bands built from symmetry-adapted Wannier functions of a density-functional
calculation. It reproduces the occupied $\pi$ bands within 3~meV
(Supplementary Figure~3 and Supplementary Note~5). The Wannier
orbitals make the counting chemical (Supplementary Figure~4). The ring center holds the three occupied
$\pi$ orbitals of a spinless benzene ring, the inversion-odd $a_{2u}$ orbital
and the even $e_{1g}$ pair, so its index is $+1$. Each triple-bond center holds
one $\pi$ bonding orbital, odd under inversion because the $p_z$ lobes reverse,
so its index is $-1$. The two kinds of center carry opposite signs in Eq.~\eqref{eq:trace}
but both contribute squared amplitudes with positive geometric weights in Eq.~\eqref{eq:bound}. Electron spin adds an identical
copy of every orbital, so each spin species carries its own odd count and its
own bound.

\begin{figure}[p]
\centering\includegraphics[width=4.15in]{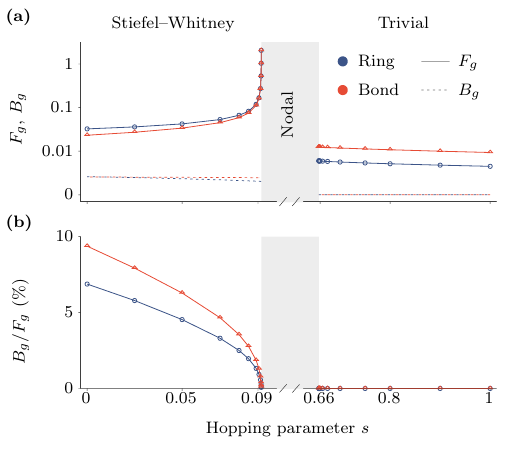}
\caption{Window fluctuations and topological bounds across the transition of $\gamma$-graphyne. (a) Window fluctuation $F_g$ (solid) and the lower estimate of $B_g$ from the finite pair search (dashed) at the ring center (navy) and at one bond center (red) as functions of the hopping parameter $s$, on an inverse hyperbolic sine scale. Threefold rotation makes the three bond centers equivalent. (b) Guaranteed fraction $B_g/F_g$ on a linear scale. It is about 7\% at the ring and 9\% at each bond in the reference crystal ($s=0$), decreases toward the gap closing and vanishes on the trivial branch. The gray band marks the nodal interval, compressed by the break of the horizontal axis.}
\label{fig:material}
\end{figure}

In the reference crystal ($s=0$), our finite search over pair sets gives a lower estimate of $B_g$ and guarantees about 7\% of the ring window fluctuation and 9\% at each bond [Fig.~\ref{fig:material}(a,b)]. The excess above the bound includes the slack in Eq.~\eqref{eq:bound} and contributions from other pairs, including rectangles centered outside the window (Supplementary Note~6). Local chemistry can also
enforce a floor. At both endpoints the six ring carbons are nearly half-filled, with three occupation eigenvalues above one half. Their count statistics alone guarantee about 18\% of the ring window fluctuation in the reference crystal and 6\% at the trivial endpoint ($s=1$) (Supplementary Table~1 and Supplementary Note~4). This local floor depends on the gap between ring occupation eigenvalues and can disappear under a symmetry-preserving deformation. An odd index protects the positivity of $B_g$ under a symmetry-preserving deformation that keeps the gap open. The value of $B_g$ can change along the deformation.

To see this directly we deform the hopping without moving any atom. We scale the hopping within each ring and across each triple bond by $1-0.4s$
and the hopping from each ring to its linkers by $1+0.4s$. Increasing $s$ from
the reference crystal at $s=0$ closes the gap at the zone edge and reopens it at the zone center after an interval of band crossings [Fig.~\ref{fig:material}(a)]. On the far side all four indices vanish, and so does the bound. The fluctuations, by contrast, stay finite, because electrons still share neighboring carbon orbitals. The trivial insulator keeps its bonds, but none of them is pinned to an empty center. The ordering of the windows changes as well, with the largest signal at the ring in the Stiefel--Whitney phase and at each bond in the trivial phase. Topology fixes the presence of a floor in every window, and the chemistry of the bonds fixes the spatial distribution of the remaining fluctuation (Supplementary Note~6). The molecular comparison at fixed integrated metric and scalar structure factor is given in Supplementary Note~7.

\subsection*{Recovering inversion parity from occupation snapshots}
We now turn the picture of Fig.~\ref{fig:window}(b) into a measurement protocol. A quantum gas microscope records the occupation of every site in a single image~\cite{Bakr2009Microscope,Sherson2010Microscope,Cheuk2015Fermions,Greif2016Imaging}. Two counting lines drawn in each image define the vertex-resolved corner signal. Averaging over orientations and integrating over each window gives $F_g$ from the same ensemble of images. The magnitudes of the amplitudes follow from two-site data, because the negative covariance of the occupations of $i$ and $\bar\imath$ equals $|a_g(i)|^2$. Each resolved pair adds a positive term to the sum in Eq.~\eqref{eq:bound}.

\begin{figure}[p]
\centering\includegraphics[width=4.15in]{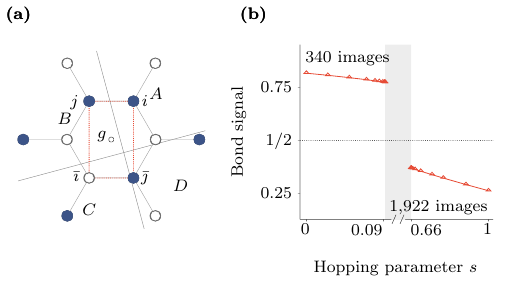}
\caption{Readout of the inversion parity from occupation snapshots. (a) Snapshot of the half-filled lattice with two counting lines through a vertex near $g$. Counts in opposite quadrants give the window fluctuation. The covariance of the pair $i$ and $\bar{\imath}$ gives the magnitude of $a_g(i)$. For connected pairs, the four-site cumulant and the two cross-pair covariances in Eq.~\eqref{eq:exchange} give the relative sign of $a_g(i)$ and $a_g(j)$. (b) Bond signal $2|a_g(i)|$ of one acetylenic bond as a function of $s$. The dotted line marks the decision threshold one half. Labels give sufficient image counts at the two endpoints for a one-sided five-standard-deviation decision at detection fidelity 0.995.}
\label{fig:readout}
\end{figure}

Recovering the index also requires the relative signs of the pair amplitudes. Two pairs with large amplitudes can cancel in Eq.~\eqref{eq:trace}, and two-site covariances cannot tell. Four-site correlations can. For the real Slater state considered here the joint occupation probabilities are determinants of submatrices of $P$, so connected correlations contain products of amplitudes around closed loops of sites~\cite{Peschel2003Correlation} (Supplementary Note~8). Higher connected correlations have already revealed the structure of doped Mott states and the topology of a Fermi sea~\cite{Koepsell2021Multipoint,TamKane2024Fermi,Daix2025Snapshots}. For two inversion pairs $(i,\bar\imath)$ and $(j,\bar\jmath)$ across $g$ the
connected four-site cumulant
$\kappa_4$ and the two-site cumulants $\kappa_2$ combine into
\begin{equation}
\begin{aligned}
 &-\tfrac12\kappa_4(i,\bar\imath,j,\bar\jmath)-\kappa_2(i,j)\,\kappa_2(i,\bar\jmath)\\
 &\qquad =a_g(i)\,a_g(j)\,\big(P_{ij}^2+P_{i\bar\jmath}^2\big)
\end{aligned}
\label{eq:exchange}
\end{equation}
[Fig.~\ref{fig:readout}(a)]. A nonzero matrix element connecting the two pairs makes the factor in parentheses positive, so the sign of Eq.~\eqref{eq:exchange} distinguishes constructive and destructive contributions to the index.

If these connections link all nonzero inversion-pair amplitudes in the reconstructed sum, comparison with a single reference pair fixes every relative sign. Reversing the reference reverses the sign of the inferred index but not its parity, so the odd parity needs no calibration. A finite field of view leaves out distant pairs, and their contribution must stay below the rounding margin of the reconstructed index (Supplementary Note~8).

A single bond distinguishes the two endpoints of our graphyne hopping path. The carbon pair across one triple-bond center contributes $2a_g(i)$ to the
index, and its magnitude $2|a_g(i)|=2\sqrt{-\mathrm{Cov}(n_i,n_{\bar\imath})}$
is the bond signal of Fig.~\ref{fig:readout}(b). At the sampled points on this path the bond signal exceeds one half on the Stiefel--Whitney branch and falls below one half on the trivial branch [Fig.~\ref{fig:readout}(b)], and at both endpoints the full index rounds to the integer suggested by this one pair. At detection fidelity 0.995, 340 images at the reference crystal and 1,922 at the trivial endpoint suffice for a one-sided five-standard-deviation decision under the respective endpoint models (Supplementary Note~8). The trivial endpoint lies closer to the threshold. With repulsive interactions the tested finite clusters retain their bond labels even after the four-site Wick identity fails (Supplementary Note~9).

\section*{Discussion}
An odd Wannier count at an empty inversion center enforces charge sharing between inversion partners and a nonzero charge fluctuation in a window around that center. The same inversion pairs carry a signed crystalline index and a positive weight in the spatial fluctuation, and the contrast between signs and squares turns the index into a lower bound. The bound is the bulk counterpart of a filling anomaly. A filling anomaly exposes displaced Wannier charge at a boundary, whereas the bound exposes it as quantum geometry inside the crystal. Quantum gas microscopes can test it with existing site-resolved imaging. In solids, tunneling spectroscopy already locates Wannier charge within the cell~\cite{Holbrook2026Imaging,Calugaru2026Observation}, and standing-wave inelastic x-ray scattering accesses density correlations at momenta separated by a reciprocal lattice vector~\cite{Schulke1991Nondiagonal,Gan2013StandingWave}. Such correlations retain information on the position of correlated charge within the cell. A solid-state test would require relating the probe response to the physical orbital positions and form factors of the model.

\section*{Methods}
\subsection*{Wannier model}
We constructed a symmetry-adapted Wannier model with twelve carbon $p_z$ orbitals per spin from a scalar-relativistic density-functional calculation (Supplementary Note~5 and Supplementary Data~1). We diagonalized the symmetrized Hamiltonian and Fourier transformed the projector onto its six occupied bands to obtain the real-space pair amplitudes. The model settings and band errors are given in Supplementary Tables~2 and 3, the Wannier centers and orbital weights in Supplementary Tables~4 and 5, and the inversion parities and indices in Supplementary Tables~6 and 7.

\subsection*{Window integration and lower bounds}
We integrated the overlap of each pair rectangle with the inversion-center windows over vertex position and cut orientation. A separate search over finite sets of inversion pairs supplied the lower estimates in Fig.~\ref{fig:material} (Supplementary Notes~3, 4 and 6). Supplementary Tables~8--11 give the reference bounds, convergence checks, hopping scan and alternative paths, respectively.

\subsection*{Statistical Analyses}
For the two endpoint measurements we enumerated the two-site occupation probabilities of the Slater state, applied independent symmetric detection errors at fidelity 0.995 and checked the decision tails by exact convolution. The image counts agreed on $64^2$ and $128^2$ momentum meshes (Supplementary Note~8 and Supplementary Table~12). Supplementary Table~13 gives the finite-cluster interaction check.

\paragraph*{Use of artificial intelligence tools}
OpenAI ChatGPT and Codex assisted literature synthesis, manuscript editing,
computational implementation, numerical analysis, and plotting scripts.
Anthropic Claude provided an independent cross-check of the manuscript.
Figures were rendered from numerical data and specified analytic models.
The authors are responsible for verification and interpretation of the results.

\section*{Data availability}
The authors will make all data needed to reproduce the results publicly
available on GitHub upon publication. During peer review, the data are
available from the corresponding author on request. Supplementary Note~10 describes the model inputs and data package.

\section*{Code availability}
The authors will make all custom code needed to reproduce the results publicly
available on GitHub upon publication. During peer review, the code is
available from the corresponding author on request. Supplementary Note~5 lists
the electronic-structure and Wannier software versions, meshes and numerical
parameters, and the review package README records the Python environment.

\bibliographystyle{naturemag}
\bibliography{references}

\section*{Acknowledgements}
This work was supported by the National Research Foundation of Korea (NRF)
grant funded by the Korea government (MSIT) (No.~RS-2026-25486466).
This research was supported by Basic Science Research Program through the
National Research Foundation of Korea (NRF) funded by the Ministry of
Education (No.~RS-2019-NR040081).

\section*{Author contributions}
\begingroup\raggedright
S.A. constructed the models, performed the theoretical calculations and wrote the manuscript. S.J. performed the density-functional-theory calculations and contributed to conceptualization. Y.K. formulated the research ideas, coordinated the project, and supervised the research.\par\endgroup

\section*{Competing interests}
The authors declare no competing interests.

\clearpage

\clearpage

\clearpage

\end{document}